\documentclass[11pt,letterpaper]{article}
\usepackage[margin=1.16in,top=1.08in,bottom=1.1in,headheight=16pt]{geometry}
\usepackage[T1]{fontenc}
\usepackage{amsmath,amsthm,mathtools,newtxtext,newtxmath}
\usepackage{microtype,booktabs,enumitem,xcolor,tikz,fancyhdr}
\usetikzlibrary{arrows.meta,calc}
\usepackage{algorithm,algpseudocode}
\usepackage{hyperref}
\definecolor{navy}{HTML}{183757}
\definecolor{pine}{HTML}{006762}
\definecolor{warm}{HTML}{AE4826}
\definecolor{ash}{HTML}{566776}
\hypersetup{colorlinks,linkcolor=navy,citecolor=pine,urlcolor=pine,
  pdftitle={How Much Common Order Can a Hash Preserve? The LSH Distortion of Ulam Similarity},pdfauthor={Ming Yang},
  bookmarksnumbered=true}
\setlist{leftmargin=1.65em,topsep=3pt,itemsep=2pt,parsep=0pt}
\allowdisplaybreaks[2]
\newtheorem{theorem}{Theorem}
\newtheorem{lemma}[theorem]{Lemma}
\newtheorem{corollary}[theorem]{Corollary}
\newtheorem{proposition}[theorem]{Proposition}
\theoremstyle{definition}

\DeclareMathOperator{\LCS}{LCS}
\DeclareMathOperator{\tr}{tr}
\DeclareMathOperator{\Sim}{sim}
\newcommand{\Prb}{\mathbb P}
\newcommand{\E}{\mathbb E}
\newcommand{\ind}{\mathbf 1}
\newcommand{\Sn}{\mathfrak S_n}
\newcommand{\opt}{\Delta_*(n)}
\newcommand{\code}[1]{\texttt{\small #1}}
\newcommand{\cX}{\mathcal X}

\newcommand{\A}{t\,2^L}
\newcommand{\err}{\eta}
\newcommand{\Y}{\mathcal Y}
\newcommand{\ch}{\prec}
\newcommand{\Rrate}{A_n}
\newcommand{\fail}{\mathsf{fail}}
\newcommand{\ok}{\mathsf{ok}}
\newcommand{\lowrate}{B_n}

\begin{document}
\thispagestyle{plain}
\begin{center}
{\fontsize{21}{24}\selectfont\bfseries How Much Common Order Can a Hash Preserve?\par}
\vspace{6pt}
{\fontsize{16}{19}\selectfont The LSH Distortion of Ulam Similarity\par}
\vspace{9pt}
{\large Ming Yang}\enspace\textperiodcentered\enspace Fudan University
\end{center}
\begin{abstract}
Two rankings can agree on a long subsequence without agreeing on a single position. Can a random partition of the space of rankings capture this common order? We study collision probabilities that approximate the normalized longest common subsequence length from below on every pair of permutations. We prove that the optimal multiplicative distortion is sublinear but has polynomial exponent one. For all sufficiently large $n$ it lies between $n\exp(-180(\log n)^{2/3})$ and $8192\,n\log\log n/\log n$.
The lower bound holds even for inner products of two distinct feature maps into the unit ball. We construct distributions on pairs of rankings whose common subsequences depend strongly on the orientations of a random tree. A product-space decomposition makes the expected score of any bounded factorization approximately low degree in these orientations. For the upper bound we give a hash that alternates record scans in opposite directions. We determine its distortion at every depth and show that $\Theta(\log\log n)$ scans suffice to reach the best order within this family. The two bounds on the same optimal distortion are verified together in Lean~4.
\end{abstract}
\section{Introduction}\label{sec:intro}

Suppose two search engines return the same documents in different orders. Agreement at equal positions can disappear under a cyclic shift by one place, even though all but one document retain their relative order. Counting concordant pairs has a different limitation. Reversing disjoint consecutive blocks of size $b$ in a list of length $n\ge 2$, with $b\mid n$, leaves a fraction $1-(b-1)/(n-1)$ of the pairs concordant. Yet a common subsequence can contain at most one item from each block, and selecting one per block attains this bound. Taking $b=\sqrt n$ makes the pair agreement tend to one and the fraction of items that can be kept together tend to zero.

These examples suggest measuring agreement by the largest set of labels on which the two orders coincide. Given two lists, this set can be found by comparing them. A hash faces a different task. It reads each list separately using shared randomness, and the only comparison of its outputs is equality. How much of the common order survives this restriction?

\paragraph{The representation problem.}
Let $\Sn$ consist of all orderings of $[n]=\{0,\ldots,n-1\}$. We write
$\Sim(\pi,\sigma)=\LCS(\pi,\sigma)/n$ for their \emph{Ulam similarity}.
A random function $h$ from $\Sn$ to a finite alphabet determines a collision matrix
$P(\pi,\sigma)=\Prb[h(\pi)=h(\sigma)]$. Both evaluations use the same function. Following the LSH distortion framework~\cite{ckpt}, we seek the least $D\ge1$ for which
\begin{equation}\label{eq:fit}
 \frac{\Sim(\pi,\sigma)}{D}\le P(\pi,\sigma)\le\Sim(\pi,\sigma)
 \qquad\text{for every }\pi,\sigma\in\Sn.
\end{equation}
Call this minimum $\opt$. The output alphabet, sampling law and evaluation procedure may all depend on $n$. All logarithms are natural.

There is a simple baseline. Use a constant function with probability $1/n$ and the identity otherwise. Every off-diagonal entry is $1/n$, so this gives distortion at most $n$. The construction discards almost all distinctions between unequal rankings. Can a more informative partition improve on this baseline by a polynomial factor?

\subsection{Main results}

\begin{theorem}[Distortion of common order]\label{thm:main}
For all sufficiently large integers $n$, writing
$\lowrate=n\exp(-180(\log n)^{2/3})$ and $\Rrate=n\log\log n/\log n$, we have
\begin{equation}\label{eq:sandwich}
                 \lowrate\ \le\ \opt\ \le\ 8192\,\Rrate .
\end{equation}
Consequently $\opt=o(n)$ and $\lim_{n\to\infty}\log\opt/\log n=1$.
\end{theorem}

In particular, for \emph{every} fixed $\varepsilon,C>0$, eventually every feasible hash has $D>Cn^{1-\varepsilon}$. The size threshold is uniform over all hash distributions. Thus one can beat the constant-collision baseline by an unbounded factor, but that factor must grow more slowly than every positive power of $n$.

The lower bound survives a relaxation that discards equality tests altogether. Suppose each ranking is assigned two real vectors, one for use on the left and one on the right. We allow the score matrix to be asymmetric.

\begin{theorem}[Bounded inner products]\label{thm:factor}
For all sufficiently large $n$, let $u_\pi,v_\pi$ be vectors of norm at most one in a real Hilbert space for every $\pi\in\Sn$. If $P(\pi,\sigma)=\langle u_\pi,v_\sigma\rangle$ satisfies~\eqref{eq:fit} for $D\ge1$, then $D\ge\lowrate$.
\end{theorem}

This includes two distinct hash functions drawn jointly, with one applied to each side. It also includes positive semidefinite scores with diagonal at most one. The requirement that the scores obey~\eqref{eq:fit} on the entire domain is essential. Theorem~\ref{thm:factor} places no restriction on the dimension of the vectors.

\paragraph{A construction and its limits.}
Our upper bound uses a common random start, a test label, and independent random priorities for successive scans. Each scan moves to the first record at or beyond the test. If it overshoots, the next scan approaches the test from the other side. The successful output contains the entire path. For $d\ge1$ let $\Delta_d(n)$ denote the distortion of this hash with $d$ scans, defined precisely in Section~\ref{sec:hash}.

\begin{theorem}[Depth of alternating scans]\label{thm:curve}
Put $d_*=\lceil\log\log n\rceil$. Uniformly over all positive integral depths $d$, for all sufficiently large $n$,
\[
  \Delta_d(n)=
  \begin{cases}
    \Theta\!\left(n(d/\log n)^{d/(d+1)}\right) & 1\le d\le d_*,\\[2pt]
    \Theta\!\left(\Rrate\right) & d\ge d_* .
  \end{cases}
\]
One pair of rankings witnesses the $\Omega(\Rrate)$ bound simultaneously for every depth. Randomizing the depth independently of the input cannot improve the order $\Rrate$ in this family.
\end{theorem}

For one, two and three scans the respective logarithmic exponents in the denominator are $1/2$, $2/3$ and $3/4$. The constants implicit in the theorem are absolute. Even if the start, test and priority order of a \emph{single} scan have an arbitrary joint law, the order at depth one is optimal for that rule, as shown in Appendix~\ref{sec:single}.

\paragraph{Where the two bounds meet.}
Table~\ref{tab:bounds} separates the unrestricted problem from the specific construction. Theorems~\ref{thm:main} and~\ref{thm:factor} determine the polynomial exponent for partitions and for unit-ball scores. Theorem~\ref{thm:curve} resolves even the logarithmic factors for alternating scans. A better unrestricted upper bound would therefore require a change to the scheme beyond adding more scans.

\subsection{Proof ideas}\label{sec:ideas}

\paragraph{Making common order detectable only through many choices.}
Assign an independent random word to each label and sort the labels. To form a second ranking, transform each word by a randomly selected member of a shared collection of tree permutations and sort again. Each tree level can preserve or reverse the order of its children up to a cyclic shift. With few preserving levels the two rankings have a short common subsequence on every outcome. With all levels preserving, some large subset is ordered consistently in expectation.

A score may inspect all $n$ labels, so controlling small restrictions of the trees does not by itself control the score. We condition on the shared permutations. The independent choices of a tree for each label then give a product of identical averaging operators. Its action on centered functions is typically small. Decomposing the feature maps by active coordinates shows that the high-order terms have small \emph{total} contribution, independently of the feature dimension. In the remaining terms only a few words are queried at once. Their images can detect a change of direction only at levels where two of these words first separate.

The outcome is one low-degree approximation valid across all choices of orientations. A finite-difference identity transfers an upper bound from the configurations with short common subsequences to the all-preserving configuration. The lower constraint in~\eqref{eq:fit} then forces large distortion.

\paragraph{Recovering order by returning to a missed label.}
For the construction, a common subsequence supplies candidate turning points. Count alternating paths along it at separated length scales. A single average over possible starts bounds the sum of the stretches that the two rankings impose on a path. This controls both the chance of making each turn and the product of the transition costs. Summing over step lengths produces a harmonic factor at each level. A sparse common subsequence placed after a reversed prefix gives the converse by a weighted estimate that controls both scan directions at once.

\section{Related work}\label{sec:related}

\paragraph{From exact collision probabilities to distortion.}
Minwise hashing realizes Jaccard similarity exactly~\cite{broder,bcfm}. The minimum of a union in a random order is uniform on that union, and the two minima agree precisely when this element belongs to the intersection. On complete rankings of the same labels this procedure always collides. An order-sensitive analogue needs to account for the fact that a largest common subsequence is chosen jointly by the two lists.

Charikar~\cite{charikar} developed the collision formulation of similarity estimation and gave a necessary condition for exact representation. The complementary dissimilarity must embed isometrically into $\ell_1$. Chierichetti and Kumar~\cite{ckfun} characterized scalar transformations preserving LSHability. The multiplicative distortion model of Chierichetti, Kumar, Panconesi and Terolli~\cite{ckpt} instead allows the approximating score to vary between pairs with the same similarity. They obtained tight bounds for several set similarities, including a limiting distortion of two for S{\o}rensen--Dice and Braun--Blanquet. A hash can therefore use the full arrangement of labels even when the target depends only on LCS length.

\paragraph{Hashing for near-neighbor search.}
In the threshold formulation of Indyk and Motwani~\cite{im}, a hash must give adequate collision probability on near pairs and suppress collisions on far pairs. Lower bounds in that model constrain the ratio of logarithms of the two probabilities. O'Donnell, Wu and Zhou~\cite{owz} use noise stability on the Hamming cube to obtain such a bound. Our proof also studies averages of scores on correlated inputs. Here the correlation is controlled by a set of tree levels, and the transfer uses a degree bound in these levels. The quantity being bounded is the smallest multiplicative loss over the whole similarity matrix. An algorithm required to distinguish only two thresholds need not satisfy~\eqref{eq:fit}.

\paragraph{Asymmetry and matrix factorizations.}
Asymmetric hashing can change what is possible for threshold inner product search~\cite{ns}. Distance-sensitive hashing~\cite{acps} allows a pair of random functions with a prescribed distance-dependent collision profile. Neyshabur, Makarychev and Srebro~\cite{nms} relate generalized, signed clustering representations to the max norm. In our setting the entries are unshifted scores and the approximation is pointwise and multiplicative. A shift can swamp the smallest entries, which are $1/n$. Section~\ref{sec:model} uses bounded factorizations as a relaxation and deduces a consequence for the classical $\gamma_2$ norm~\cite{mnt}.

\paragraph{Permutation metrics and common subsequences.}
Charikar and Krauthgamer~\cite{ck} embedded the Ulam distance $d_U=n-\LCS$ into $\ell_1$ with distortion $O(\log n)$. Andoni and Krauthgamer~\cite{ak} obtained a near-matching barrier through communication lower bounds. Product metrics enable alternative near-neighbor algorithms~\cite{aik}. Charikar, Geri, Kim and Kuszmaul~\cite{cgkk} gave a randomized embedding into Hamming space that also carries alignment information. These are multiplicative guarantees on the distance.

To see the difference, let $\pi$ be the identity and form $\sigma_r$ by listing the largest $r$ labels increasingly and the remaining labels decreasingly. No increasing subsequence can use both blocks, so $\LCS(\pi,\sigma_r)=r$ for $1\le r\le n$. For $r=1$ and $r=\lfloor\sqrt n\rfloor$, the two distances have ratio tending to one while the two similarities differ by a factor $\lfloor\sqrt n\rfloor$. Even a good approximation to a large distance may therefore reveal little about the common subsequence.

\paragraph{LSH distortion on permutations.}
Chierichetti, Giacchini, Kumar and Tani~\cite{cgkt} gave a record-based upper bound of $O(n/\sqrt{\log n})$ for Ulam similarity. Their lower bound uses positive semidefiniteness and amplification of an eight-label example by a wreath product. It yields $\Omega(n^{0.12})$ along $n=8^{2^j}$. They also established linear distortion for Cayley similarity. Our depth-one scan uses their record test. In subsequent scans the turning point depends on the input, and agreement on an entire sequence of turns certifies a collision. The general lower bound uses random input distributions and applies to every sufficiently large size, including for nonsymmetric factorizations. In particular it excludes a square-root bound up to polylogarithmic factors, a possibility discussed in Section~8 of their full version.

\begin{table}[t]
\centering
\caption{Bounds for normalized LCS. The last two rows restrict the hash family. A lower bound in either of those rows does not extend to all random partitions.}\label{tab:bounds}
\small
\setlength{\tabcolsep}{5pt}
\renewcommand{\arraystretch}{1.17}
\begin{tabular*}{\linewidth}{@{\extracolsep{\fill}}lll@{}}
\toprule
Model & Distortion lower bound & Distortion upper bound\\
\midrule
Random partitions~\cite{cgkt} & $\Omega(n^{0.12})$ on a sequence & $O(n/\sqrt{\log n})$\\
Random partitions, Thm.~\ref{thm:main} & $n\exp(-180(\log n)^{2/3})$ & $O(n\log\log n/\log n)$\\
Unit-ball scores, Thm.~\ref{thm:factor} & $n\exp(-180(\log n)^{2/3})$ & $O(n\log\log n/\log n)$\\
\midrule
Alternating scans, Thm.~\ref{thm:curve} & \multicolumn{2}{c}{$\Theta(n\log\log n/\log n)$ over all depths}\\
One scan, App.~\ref{sec:single} & \multicolumn{2}{c}{$\Theta(n/\sqrt{\log n})$ over all seed laws}\\
\bottomrule
\end{tabular*}
\end{table}

\section{From random partitions to bounded inner products}\label{sec:model}

An arbitrary matrix can meet~\eqref{eq:fit} with $D=1$ by taking $P=\Sim$. What does realizability as a collision matrix impose?

\subsection{What the hash is allowed to do}

\begin{proposition}[Partition representation]\label{prop:hull}
The set of all collision matrices on $\Sn$ is the convex hull of the matrices
$K_{\mathcal P}(\pi,\sigma)=\ind\{\pi,\sigma\text{ belong to the same part of }\mathcal P\}$,
where $\mathcal P$ ranges over partitions of $\Sn$. The minimum in~\eqref{eq:fit} is attained.
\end{proposition}
\begin{proof}
For a deterministic function, equality of outputs partitions the domain into fibers. Drawing the function induces a law on partitions. Conversely, fix a total order of $\Sn$. Output the least member of each part. This realizes any law on partitions with at most $n!$ output symbols.

The hull is compact because there are finitely many partitions. Intersect its product with $[1,n]$ with all the closed constraints in~\eqref{eq:fit}. This compact set is nonempty by the constant--identity mixture from Section~\ref{sec:intro}. The distortion coordinate attains a minimum there, which is also globally optimal.
\end{proof}

\paragraph{A useful relaxation.}
For a jointly sampled pair of functions $(f_\omega,g_\omega)$, take a common finite alphabet $\Y$ and let $w_\omega$ be the probability of the pair. Since the domain and alphabet are finite, we may sum over the distinct pairs of tables. Define coordinates indexed by $(\omega,a)$ by
\[
 u_\pi(\omega,a)=\sqrt{w_\omega}\,\ind\{f_\omega(\pi)=a\},\qquad
 v_\sigma(\omega,a)=\sqrt{w_\omega}\,\ind\{g_\omega(\sigma)=a\}.
\]
Exactly one coordinate for each seed is nonzero whenever the seed has positive mass. Both vectors have norm one and
\begin{equation}\label{eq:feature}
 \langle u_\pi,v_\sigma\rangle
 =\sum_\omega w_\omega\ind\{f_\omega(\pi)=g_\omega(\sigma)\}.
\end{equation}
The ordinary hash uses $f_\omega=g_\omega$. We will retain only the norm bounds. Since the inputs are finite, the span of all $u_\pi,v_\sigma$ has dimension at most $2n!$, even when their ambient space is infinite.

\begin{corollary}\label{cor:cross}
The bound $D\ge\lowrate$ of Theorem~\ref{thm:factor} holds for joint laws on a pair of hash functions under~\eqref{eq:fit}. It also holds for any real positive semidefinite matrix satisfying~\eqref{eq:fit}.
\end{corollary}
\begin{proof}
Use~\eqref{eq:feature} in the first case. In the second, a Gram representation has squared vector norms equal to the diagonal entries, each at most $\Sim(\pi,\pi)=1$.
\end{proof}

\subsection{A consequence for the normalized LCS matrix}

Write $M_n=(\Sim(\pi,\sigma))_{\pi,\sigma\in\Sn}$. The factorization norm $\gamma_2(M_n)$ is the infimum, over all exact real factorizations $(M_n)_{\pi,\sigma}=\langle a_\pi,b_\sigma\rangle$, of
$\max_\pi\|a_\pi\|_2\max_\sigma\|b_\sigma\|_2$. Equivalently, minimize the product of the maximum row norms of $U,V$ over $M_n=UV^\top$.

\begin{corollary}\label{cor:gamma}
For all sufficiently large $n$, $\gamma_2(M_n)\ge \lowrate$.
\end{corollary}
\begin{proof}
Let $a,b$ be the maximum row norms in any such factorization. Since the diagonal equals one, $ab\ge1$. Dividing the two families by $a$ and $b$ gives unit-ball scores $M_n/(ab)$. They satisfy~\eqref{eq:fit} with $D=ab$. Apply Theorem~\ref{thm:factor} and take the infimum.
\end{proof}

This corollary concerns an exact factorization. The constructive upper bound on distortion produces a matrix inside the allowed interval. It does not give a corresponding upper bound on $\gamma_2(M_n)$.

\subsection{The finite inequality behind the lower bound}\label{sec:finiteintro}

We give the finite statement before constructing its witnesses. Choose a word length $L$, a radix $b$, a number of trees $t$ and an integer moment parameter $k$, all positive. Set
\[
      N=b^L,\qquad A=\A,\qquad \eta=\frac{Nk^{2k}}{t^k}.
\]
The three quantities have different roles. $N$ controls ties, $A$ counts the classes in an order argument, and $\eta$ bounds a mixing error.

\begin{theorem}[Finite obstruction]\label{thm:finite}
Suppose $N\ge 2n^2$. If a score matrix has the unit-ball factorization of Theorem~\ref{thm:factor} and satisfies~\eqref{eq:fit} with $D\ge1$, then
\begin{equation}\label{eq:finite}
   n\le 2DA\big[3^L(A b^{2k}+n\eta)+n\eta\big].
\end{equation}
\end{theorem}

We prove this inequality in three steps. Section~\ref{sec:trees} gives distributions indexed by $S\subseteq[L]$ whose expected scores $p(S)$ must satisfy incompatible-looking bounds at small $S$ and at $S=[L]$. Section~\ref{sec:kernel} approximates the score by a sum of local tests on the trees. Section~\ref{sec:transfer} shows that each test can depend on only a few orientations and uses this fact to compare the two regimes. Here and below $[m]=\{0,\dots,m-1\}$.

\section{A distribution indexed by digit orientations}\label{sec:trees}
\subsection{Random permutations of words}
Give $\cX=[b]^L$ lexicographic order. Write $N=b^L$. We view a word as a leaf of a rooted $b$-ary tree of depth $L$. Each digit is also an element of the cyclic group of size $b$. An orientation mask $S\subseteq[L]$ specifies the forward levels. For a word $x$, let $x_{<j}$ denote its prefix before digit $j$. A random tree map $T$ has coordinates
\[
  T(x)_j =
    \begin{cases}
      u_{j,x_{<j}} + x_j \pmod b & j\in S,\\
      u_{j,x_{<j}} - x_j \pmod b & j\notin S ,
    \end{cases}
\]
where the offsets for distinct level-prefix pairs are independent and uniform. Two distinct words first differ at the same digit before and after applying $T$, so $T$ is a permutation. For every fixed $x$, the image $T(x)$ is uniform on $\cX$.

\subsection{Two rankings from a shared collection of trees}
Draw $t$ independent copies $T_1,\dots,T_t$ with the same $S$. Independently for each label $i$ draw a uniform word $X_i$ and a uniform index $C_i\in\{1,\dots,t\}$, independently of the maps and of each other. Set $Y_i=T_{C_i}(X_i)$. The left ranking sorts the labels by $X_i$, breaking ties by increasing label. The right ranking sorts by $Y_i$, breaking ties by decreasing label. Denote their LCS length by $K_S$, and the expectation of $P$ on the resulting pair by $p(S)$. Thus $P$ is fixed before choosing $S$ or generating the rankings. All its randomness, if any, has already been averaged out.

\begin{figure}[tb]
\centering
\begin{tikzpicture}[x=1cm,y=1cm,>=Stealth]
\foreach \offset/\mask/\ordering/\lis/\score in {
0/{\varnothing}/{8,7,6,5,4,3,2,1}/{3}/1,
4.34/{\{0\}}/{4,3,2,1,8,7,6,5}/{3,7}/2,
8.68/{\{0,1,2\}}/{1,2,3,4,5,6,7,8}/{1,2,3,4,5,6,7,8}/8}{
\begin{scope}[shift={(\offset,0)}]
\node[text=navy] at (1.78,1.76) {$S=\mask$};
\foreach \i in {1,...,8}{
  \draw[ash!12,line width=.32pt] (.43*\i-.16,-1.11)--(.43*\i-.16,1.11);
}
\foreach \i [count=\j] in \ordering{
 \draw[ash!50,line width=.62pt] (.43*\i-.16,.91)--(.43*\j-.16,-.91);
 \node[font=\small,text=ash] at (.43*\j-.16,-1.13) {\i};
 \node[font=\small,text=ash] at (.43*\i-.16,1.13) {\i};
}
\foreach \k in \lis{
 \foreach \i [count=\j] in \ordering{
 \ifnum\i=\k
 \draw[pine,line width=1.36pt] (.43*\i-.16,.91)--(.43*\j-.16,-.91);
 \fill[pine] (.43*\i-.16,.91) circle (1.25pt) (.43*\j-.16,-.91) circle (1.25pt);
 \node[font=\small\bfseries,text=pine] at (.43*\j-.16,-1.13) {\i};
 \node[font=\small\bfseries,text=pine] at (.43*\i-.16,1.13) {\i};
 \fi}}
\node[text=pine] at (1.78,-1.76) {$\LCS=\score$};
\end{scope}}
\end{tikzpicture}
\caption{One tree, eight labels. The words are the eight strings in $\{0,1\}^3$ in lexicographic order, viewed in radix three. At every node take $x\mapsto x$ on forward levels and $x\mapsto 2-x$ on backward levels. Top and bottom rows give the two orders. A largest noncrossing set of links (green) is a longest common subsequence. The proof allows independent cyclic shifts at all nodes.}
\label{fig:orient}
\end{figure}
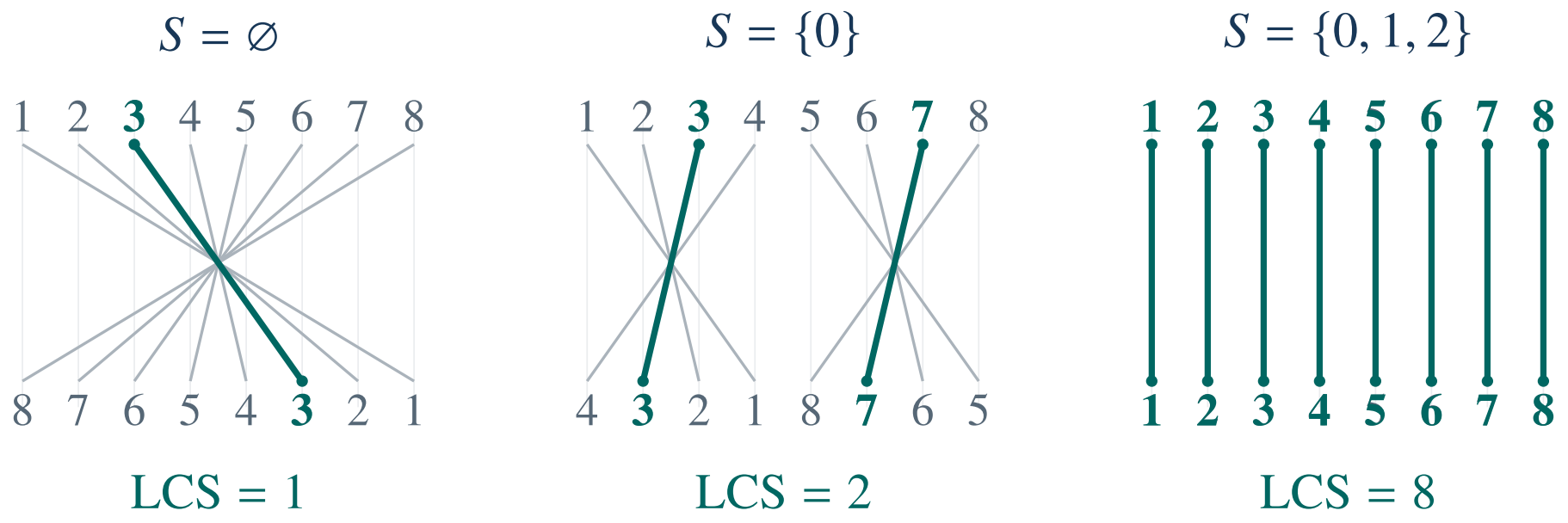

Figure~\ref{fig:orient} isolates the effect of reversing levels. Two further ingredients are needed in the proof. Random shifts hide the orientation of a level from a test seeing only a single child at every relevant node. Multiple trees weaken correlations even for a test that reads the complete rankings. We must allow the LCS estimates to deteriorate with the number of trees.

\subsection{Controlling order despite wraparound}

\begin{lemma}[Separation of the input distributions]\label{lem:geom}
Write $A=\A$. For every $S$, $K_S\le A b^{|S|}$ deterministically. If $N\ge2n^2$, then $\E K_{[L]}\ge n/(2A)$.
\end{lemma}
\begin{proof}
Each cyclic map on a digit has at most two intervals of monotonicity, cut at the wrap. For the forward map use the bit recording whether $u+x_j<b$. For the backward map record whether $x_j\le u$. Give each label the color formed by its chosen tree index and its $L$ wrap bits. There are at most $A$ colors. For two labels of the same color and distinct words, the offsets at their first differing digit agree. Their order is preserved precisely when that digit is forward.

In a common subsequence two labels of the same color cannot have equal words because the tie orders are opposite. If their words agree in all forward digits, the first differing digit reverses their order. Thus the forward digits must distinguish every pair of labels of one color in the subsequence. This proves the deterministic upper bound.

For the all-forward set, when the $X_i$ are distinct, the largest color class itself gives a common subsequence of length at least $n/A$. The probability of a duplicate is at most $\binom n2/N\le1/2$. Taking the expectation proves the claim.
\end{proof}

The two estimates deliberately treat repeated words differently. The deterministic upper bound must hold even when ties are abundant. The lower bound may discard every sample with a tie because the LCS is nonnegative. Conditioning both experiments on distinct words would destroy the independent coordinates needed in Section~\ref{sec:kernel}.

The tie rules change only the input distribution. They place no condition on how the score is evaluated. Equation~\eqref{eq:fit} and Lemma~\ref{lem:geom} give, when $N\ge 2n^2$,
\begin{equation}\label{eq:gap}
   n p(S)\le A b^{|S|},\qquad
   n/(2DA)\le n p([L]) .
\end{equation}

\clearpage
\section{Local tests for scores on entire rankings}\label{sec:kernel}

The sorting rules inspect all the labels. Even a single coordinate of a feature vector can therefore depend on every word. We will approximate the \emph{average score} as a linear combination of functions that each inspect the images of very few distinct words. No approximation to either sorting rule is needed.

\subsection{The conditional product operator}
Fix the permutations $T=(T_1,\ldots,T_t)$ of a finite alphabet $\cX$ of size $N\ge1$. In this section the probability measure on $\cX$ and its Cartesian powers is uniform. Write $U_i f(x)=f(T_i(x))$ and let $\Pi$ denote projection onto the constants. The operator
\[
 M=\frac{1}{t}\sum_{i=1}^t U_i
\]
is the conditional expectation operator for a single coordinate. More precisely, given $X_j=x$ and $T$, we have $\E[f(Y_j)\mid X_j=x,T]=(Mf)(x)$. Since the tree indices are drawn independently across labels, the corresponding operator on the tuple of words is $M^{\otimes n}$. This product description is conditional on the trees. Averaging the trees before taking the product would lose the shared randomness.

Each $U_i$ is an isometry preserving constants and means. In particular $M\Pi=\Pi M=\Pi$. Denote by $\rho=\rho(T)$ the operator norm of $M$ on the mean-zero subspace, taking $\rho=0$ when this subspace is trivial. Then $0\le\rho\le1$.

\begin{lemma}[Mixing by independent maps]\label{lem:moment}
Let the $T_i$ be independent draws from the same permutation generator with a uniform seed in a finite nonempty set. Assume that each fixed word has a uniform image. For any integer $k\ge1$,
\begin{equation}\label{eq:eta}
       \E_T\rho^{2k}\le \err,\qquad \err=\frac{Nk^{2k}}{t^k}.
\end{equation}
\end{lemma}
\begin{proof}
The assertion is immediate for $N=1$. Restrict all operators in this proof to the mean-zero subspace. On the full space $\E U_i=\Pi$ by the uniform image hypothesis, so on this subspace $\E U_i=\E U_i^*=0$. Since $M^*M$ is positive semidefinite, its largest eigenvalue $\rho^2$ satisfies
\[
 \rho^{2k}\le\tr((M^*M)^k)
 =t^{-2k}\sum_{i_1,\ldots,i_{2k}=1}^{t}
    \tr(U_{i_1}^*U_{i_2}\cdots U_{i_{2k-1}}^*U_{i_{2k}}).
\]
If an index occurs exactly once, condition on all other permutations. Linearity in the remaining operator makes the term vanish in expectation. This argument uses no commutativity.

A surviving index sequence uses at most $k$ distinct indices. It can be specified by $k$ entries from $\{1,\ldots,t\}$, padding by repetitions if needed, and a choice of one of these $k$ slots for each of $2k$ positions. There are at most $t^k k^{2k}$ encodings. Each product is an isometry, and the absolute value of its trace is at most $N$. Multiplication by $t^{-2k}$ proves~\eqref{eq:eta}.
\end{proof}

This is a trace-moment argument of the kind used to analyze averages of random permutations in expansion problems~\cite{ar}. We only need a bound on a moment. In particular we need neither a simultaneous guarantee over the masks nor independence of a tree's images at different words.

\subsection{Truncating the number of active coordinates}

Call a functional of $T$ a \emph{test on $B$} if its value is determined by $T_i(x)$ for $x\in B\subseteq\cX$ and every $1\le i\le t$. Write $\mathcal V_r$ for the real linear span of tests on sets of size at most $r$. The set of words may vary from one summand to the next.

\begin{lemma}[Local approximation]\label{lem:truncate}
Let $F,G:\cX^n\to\mathbb R^m$ take values in the Euclidean unit ball. There is a single $Q\in\mathcal V_{2k}$ such that for every deterministic tuple of permutations $T$,
\begin{equation}\label{eq:qdet}
 \left|\E_{X,C}\langle F(X),G(Y)\rangle-Q(T)\right|\le\rho(T)^{2k}.
\end{equation}
Here the $X_j,C_j$ are independent uniform words and indices, and $Y_j=T_{C_j}(X_j)$.
\end{lemma}
\begin{proof}
Write $f_a,g_a$ for coordinates of $F,G$. Conditional independence gives the identity
\begin{equation}\label{eq:tensor}
     \E_{X,C}\langle F(X),G(Y)\rangle
      =\sum_{a=1}^m\langle f_a,M^{\otimes n}g_a\rangle_{L_2}.
\end{equation}
We use the orthogonal decomposition on a product space~\cite[Chapter~8]{odonnell}. For a subset $I$ of the label set, let $\Pi_j$ average just coordinate $j$ and put
\[
 f_I=\left(\prod_{j\in I}(\mathrm{Id}-\Pi_j)\right)
             \left(\prod_{j\notin I}\Pi_j\right) f .
\]
These projections commute across coordinates. Expanding the product of the identities $\mathrm{Id}=(\mathrm{Id}-\Pi_j)+\Pi_j$ yields $f=\sum_I f_I$. Components with different index sets are orthogonal, since one is constant and the other centered in a coordinate where their sets differ. In particular $\sum_I\|f_I\|_2^2=\|f\|_2^2$.

Since $M$ commutes with $\Pi$, $M^{\otimes n}$ preserves each component. Its operator norm on component $I$ is at most $\rho^{|I|}$. To see this, freeze every coordinate but one in $I$ and apply the mean-zero estimate to that fiber. Averaging the squared estimate over the other coordinates gives a factor $\rho^2$ in squared norm. Repeat for all active coordinates, using commutation to retain the other centering conditions.

Only matching components contribute to~\eqref{eq:tensor}. Define
\[
 Q(T)=\sum_{a=1}^m\sum_{|I|\le 2k}
       \langle (f_a)_I,M^{\otimes n}(g_a)_I\rangle_{L_2}.
\]
For a fixed assignment $(x_j)_{j\in I}$ of the active words, the integrand after averaging the indices uses only $T_i(x_j)$ for $j\in I$. It is a test on $\{x_j:j\in I\}$, of size at most $2k$ even if some words coincide. The remaining finite averages are linear combinations. Hence $Q\in\mathcal V_{2k}$.

For $|I|>2k$ use $\rho^{|I|}\le\rho^{2k}$, Cauchy--Schwarz and $2ab\le a^2+b^2$. The total error is at most
\begin{align*}
 \frac{\rho^{2k}}{2}\sum_{a,I}
    \big(\|(f_a)_I\|_2^2+\|(g_a)_I\|_2^2\big)
 &=\frac{\rho^{2k}}2
   \left(\E_X\|F(X)\|_2^2+\E_X\|G(X)\|_2^2\right)\\
 &\le \rho^{2k}.
\end{align*}
There is no factor depending on $m$.
\end{proof}

\paragraph{Returning to the rankings.}
Take $F(x)$ to be $u$ evaluated on the left sorting rule applied to $x$, and $G(y)$ to be $v$ evaluated on the right sorting rule applied to $y$. Neither function uses the orientation set. For each $S$, apply Lemma~\ref{lem:moment} to the corresponding tree generator. With the \emph{same} functional $Q$ from Lemma~\ref{lem:truncate}, we obtain
\begin{equation}\label{eq:approx}
       |p(S)-q(S)|\le\err,\qquad
       q(S)=\E_{T\mid S}Q(T).
\end{equation}
Only the distribution in the expectation changes with $S$. Allowing a different functional for every orientation set would invalidate the next step.

\section{From small orientation sets to all levels}\label{sec:transfer}

\subsection{Where can a change of orientation be detected?}
Consider $B=\{000,001,100,101\}$ in radix three. Distinct words in this set can first differ at level zero or two. At level one each occupied prefix has only child zero. Reversing the orientation at level one has no effect on the image law of $B$. The same argument works when the unique child differs from prefix to prefix, provided we adjust each offset separately.

\begin{lemma}[Branching levels]\label{lem:branch}
Fix a test on $B\subseteq\cX$ independently of $S$. Its expectation over the tree maps depends on at most $|B|$ bits of $S$.
\end{lemma}
\begin{proof}
Let $J(B)$ consist of the possible first differing digits of two distinct words of $B$. Inserting one word $z$ into $B$ can add at most one level. Indeed, if old words $x,y$ first differ from $z$ at levels $i<j$, respectively, then $x,y$ already differ first at $i$. It follows by induction that $|J(B)|\le |B|$.

Take $j\notin J(B)$. For each prefix $x_{<j}$ occurring in $B$, digit $j$ has one fixed value $a$ among all the words of $B$ with that prefix. Switching from the backward rule to the forward rule and replacing the offset $u$ there by $u-2a$ leaves every image of $B$ unchanged. Other levels use the input prefix, so their offsets can be left unchanged. This translation on seeds preserves their uniform law. Apply it to every tree. The expected test value is invariant under flipping the orientation at $j$.
\end{proof}

\subsection{Transferring the score bound}
For a function $v$ on subsets of $[L]$ define
\[
  \partial v(R)=\sum_{S\subseteq R}(-1)^{|S|}v(S).
\]
We use the sign $(-1)^{|S|}$ so the transform is its own inverse.
If $v$ depends on at most $r$ bits of its argument, then $\partial v(R)=0$ whenever $|R|>r$. Pair the subsets of $R$ that differ in one irrelevant bit. The same vanishing holds for linear combinations of such functions, even if the relevant bits differ across summands. Thus the function $q$ in~\eqref{eq:approx} satisfies this condition with $r=2k$ by Lemma~\ref{lem:branch}. Equivalently, its multilinear polynomial on the Boolean cube has degree at most $2k$.

\begin{lemma}[Extrapolation]\label{lem:interp}
If $\partial v(R)=0$ for $|R|>r$ and $|v(S)|\le E$ for $|S|\le r$, then
$|v([L])|\le 3^L E$.
\end{lemma}
\begin{proof}
The transform is an involution. In $\partial(\partial v)(T)$ the coefficient of $v(B)$ is $(-1)^{|B|}\sum_{B\subseteq R\subseteq T}(-1)^{|R|}$, equal to one for $B=T$ and zero otherwise. For $|R|\le r$ the magnitude of $\partial v(R)$ is at most $2^{|R|}E$. Sum this bound over all $R\subseteq[L]$ to conclude.
\end{proof}

\begin{proof}[Proof of Theorem~\ref{thm:finite}]
Apply~\eqref{eq:gap} to the masks $|S|\le2k$. By~\eqref{eq:approx},
$|nq(S)|\le A b^{2k}+n\err$ on those masks. Apply Lemma~\ref{lem:interp} to $nq$ and use~\eqref{eq:approx} once more at the all-forward mask. This gives
\[
 \frac{n}{2DA}\le n p([L])
   \le |n q([L])|+n\err
   \le 3^L(A b^{2k}+n\err)+n\err .
\]
The leftmost inequality uses the lower score constraint at the all-forward mask. The transfer to the right uses the upper score constraint only on small masks.
\end{proof}

\subsection{Choosing the parameters}
Three costs govern~\eqref{eq:finite}. The word count requires $L\log b$ of order $\log n$. Suppressing the term $n\eta$ requires $k\log t$ of at least this order. Up to constants the remaining logarithmic cost is $L+\log t+k\log b$. Balancing these three terms gives $k$ of order $(\log n)^{1/3}$ and $L$ of order $(\log n)^{2/3}$.

\begin{proof}[Proof of Theorem~\ref{thm:factor} and the lower bound in Theorem~\ref{thm:main}]
Set $X=\log n$ and choose
\[
 k=\lceil X^{1/3}\rceil,\qquad L=k^2,\qquad
 b=\lceil e^{3k}\rceil,\qquad t=\lceil e^{12k^2}\rceil .
\]
For $X\ge1$, $N\ge\exp(3k^3)\ge n^3$, hence the size condition holds. Rounding increases each logarithm by at most one, so
\[
 \log(n\err)\le k^3 + 4k^3 + 2k^2 -12k^3\le0 .
\]
Also $A\le e^{15k^2}$, $b^{2k}\le e^{8k^2}$ and $3^L\le4^L\le e^{4k^2}$. Since $k\ge1$, bounding the three terms after expansion gives
\[
   2A\big[4^L(A b^{2k}+n\err)+n\err\big]
       \le 6e^{42k^2}\le e^{45k^2}\le e^{180X^{2/3}} .
\]
Here $k\le2X^{1/3}$. Theorem~\ref{thm:finite} now gives $D\ge\lowrate$ for every permitted factorization. Equation~\eqref{eq:feature} gives the same bound for the minimum over random hashes. Since $\varepsilon X-180X^{2/3}\to+\infty$ for each fixed $\varepsilon>0$, this excludes every constant multiple of $n^{1-\varepsilon}$. Combining with $\opt\le n$ gives the logarithmic limit.
\end{proof}

\section{A construction by alternating record scans}\label{sec:hash}

We now turn to the upper bound. The random trees served only to construct test inputs. The hash below uses the given list directly. In the remainder of the paper $S$ abbreviates $\Sim(\pi,\sigma)$ for a fixed pair. A \emph{record} is a new maximum of a random priority order. A useful property of two rankings with shared priorities is that the record labels common to the two scans must appear in increasing priority order in both. The challenge is to retain a comparable certificate after several scans that start from input-dependent positions.

\subsection{The hash on one ranking}

For an order $\pi$, let $\pi^{+}$ be the forward order and $\pi^{-}$ its reverse. Write $u\le_\rho v$ when $u$ precedes or equals $v$ in an order $\rho$. An interval such as $[u,v]_\rho$ is a set of labels. A scan starting at $u$ in order $\rho$ with priority permutation $\tau$ records a label $a$ if $u\le_\rho a$ and $\tau(a)$ is largest on $[u,a]_\rho$. The first scanned label is always a record.

Draw $z,y$ uniformly with replacement and sample independent uniform priority permutations $\tau_1,\ldots,\tau_d$, independently of $z,y$. Algorithm~\ref{alg:alt} alternates directions, starting forward. Each scan may pass an earlier anchor, using the entire list from its start in the chosen direction.

\begin{algorithm}[htb]
\caption{Alternating record hash on a single ranking $\pi$}\label{alg:alt}
\begin{algorithmic}[1]
\Require Shared seed $(z,y,\tau_1,\ldots,\tau_d)$
\State $x_0\gets z$
\For{$j=1,\ldots,d$}
  \State $\rho\gets\pi^{+}$ if $j$ is odd, and $\pi^{-}$ otherwise
  \If{$y<_\rho x_{j-1}$} \Return $(\fail,\pi)$ \EndIf
  \State $x_j\gets$ first $a\ge_\rho y$ with $\tau_j(a)=\max_{b\in[x_{j-1},a]_\rho}\tau_j(b)$
  \If{no such $a$ exists} \Return $(\fail,\pi)$ \EndIf
\EndFor
\If{$x_d\ne y$} \Return $(\fail,\pi)$ \EndIf
\State \Return $(\ok,x_0,\ldots,x_d)$
\end{algorithmic}
\end{algorithm}

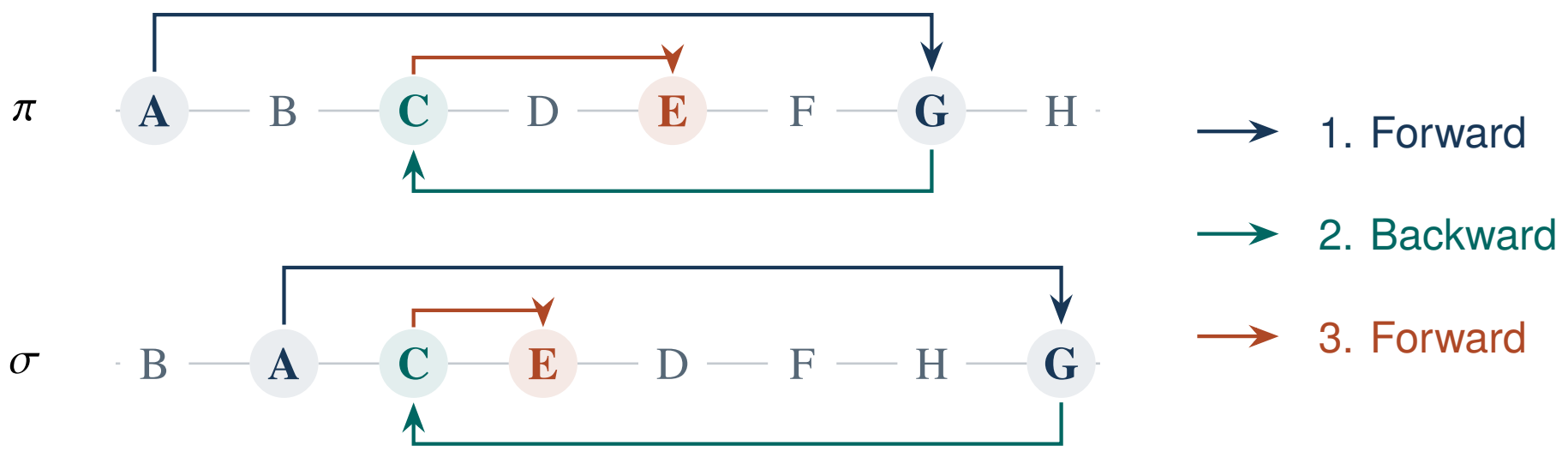
\begin{figure}[htb]
\centering
\begin{tikzpicture}[x=1cm,y=1cm,>=Stealth,
  every node/.style={font=\small}, glyphnode/.style={circle,inner sep=1pt,minimum size=5.3mm}]
\foreach \row/\seq/\st/\goal/\out/\name in {
0/{A,B,C,D,E,F,G,H}/1/5/7/{\pi},
-1.95/{B,A,C,E,D,F,H,G}/2/4/8/{\sigma}}{
\begin{scope}[shift={(0,\row)}]
\node at (0,0) {$\name$};
\draw[ash!35,line width=.5pt] (.7,0)--(8.3,0);
\foreach \s [count=\x] in \seq{
  \node[glyphnode,fill=white,text=ash] at (\x,0) {\s};}
\node[glyphnode,fill=navy!9,text=navy] at (\st,0) {\textbf{A}};
\node[glyphnode,fill=pine!11,text=pine] at (3,0) {\textbf{C}};
\node[glyphnode,fill=warm!12,text=warm] at (\goal,0) {\textbf{E}};
\node[glyphnode,fill=navy!9,text=navy] at (\out,0) {\textbf{G}};
\draw[->,navy,thick] (\st,.3) -- ++(0,.44) -| (\out,.30);
\draw[->,pine,thick] (\out,-.3) -- ++(0,-.32) -| (3,-.30);
\draw[->,warm,thick] (3,.28) -- ++(0,.13) -| (\goal,.28);
\end{scope}}
\foreach \h/\col/\directiontext in {0/navy/{1. Forward},-.79/pine/{2. Backward},-1.58/warm/{3. Forward}}{
  \draw[->,\col,thick] (9.05,\h-.16)--(9.68,\h-.16);
  \node[anchor=west,text=\col,font=\small\sffamily] at (9.85,\h-.16) {\directiontext};}
\end{tikzpicture}
\caption{A collision gained at depth three. The start is $A$ and the test label is $E$. For the first scan rank $G$ above $A$ above the rest. For the second rank $C$ above $G$ above the rest. For the third rank $E$ highest. Both inputs produce $(A,G,C,E)$, although the positions of the labels differ. Ending after one or two scans would return the tagged input.}
\label{fig:example}
\end{figure}

Figure~\ref{fig:example} shows a successful path. Including $z$ and $y$ in the output is redundant but convenient. The failure alphabet is disjoint from the success alphabet. For fixed $n,d$ the union is finite, as required in~\eqref{eq:fit}. A direct implementation takes $O(nd)$ worst-case time per input, given priority arrays and inverse positions, and writes at most $O(n+d)$ labels. The theorem concerns distortion. The tagged failure can be as large as the input, so this construction by itself gives no short-sketch guarantee.

\subsection{Why the path prevents excess collisions}
Returning only a success bit would allow the two scans to certify a label through unrelated intermediate records. We instead insist on agreement at every turn. The proof compares two possible test labels under the same remaining seed.

\begin{lemma}[Order and persistence]\label{lem:chain}
Write $p_d$ for the collision probability of Algorithm~\ref{alg:alt}. For all pairs of rankings and all $d\ge1$,
\[
   1/n\ \le\ p_d\ \le\ p_{d+1}\ \le\ S .
\]
\end{lemma}
\begin{proof}
Identical inputs collide for every seed. On distinct inputs, a collision requires both scans to succeed with the very same path. Fix $z$ and the priorities. Vary $y$ and collect the labels for which the two inputs collide. We show that these labels form a common subsequence.

Suppose two collected labels $u,v$ are in opposite orders in the two rankings. Their paths begin at the same $z$. Whenever their starts at a level agree, the first record at or after a test is a nondecreasing function of the test position in the scan direction. Distinct records have strictly increasing priority in that direction. Thus distinct next endpoints would have to be in opposite priority orders in the two rankings. The shared priorities exclude this, even when the scan direction reverses. Induction forces the paths to end at the same label, contradicting $u\ne v$. At most $\LCS(\pi,\sigma)$ tests can therefore collide. Averaging over $y$ and the other choices proves the upper bound.

If $y=z$, all scans record $y$ immediately. More generally, once a path reaches $y$, every extension stays there. Coupling successive depths by a common prefix of priorities proves monotonicity.
\end{proof}

At depth one, the collision event is exactly that of the independent uniform record test of~\cite{cgkt}. At depth two, after both lists reach the same first endpoint $a$, the only remaining test is whether $y$ has highest second priority on both intervals from $a$ back to $y$. At larger depths, retaining the entire path permits the order argument even if two scans take place on different sets of intervening labels.

\section{Analysis of the construction}\label{sec:upper}
\subsection{Turning points on a common subsequence}
The previous lemma proves the right-hand inequality of~\eqref{eq:fit}. For the left-hand inequality we need a lower bound on collision probability. We will only count successful paths whose endpoints all belong to a fixed common subsequence. This restriction is a proof device. Neither hash evaluation knows the other ranking or the subsequence.

Fix two input orders $\pi,\sigma$. When we work at level $j$, the two current orders are the original orders read in direction $\varepsilon_j=(-1)^{j-1}$. For comparable endpoints in that direction, write
\[
  U_j(z,a)=[z,a]_{\pi^{\varepsilon_j}}\cup[z,a]_{\sigma^{\varepsilon_j}},
  \qquad W_j(z,a)=|U_j(z,a)|.
\]
For a proposed sequence $x_0,\ldots,x_d$ the test is always $y=x_d$. Let $q_j$ be the probability over $\tau_j$ that both scans starting at $x_{j-1}$ stop at $x_j$ on this test. Set $q_j=0$ if either order puts the test outside the proposed interval.

\begin{lemma}[Counting paths]\label{lem:sum}
For any set $\mathcal P$ of distinct label sequences of length $d+1$,
\[
   n^2p_d \ \ge\ \sum_{x\in\mathcal P}\prod_{j=1}^d q_j(x).
\]
\end{lemma}
\begin{proof}
A sequence specifies the two sampled labels $z=x_0$ and $y=x_d$, with joint probability $1/n^2$. Conditional on these labels, the proposed endpoints are fixed, so the $d$ constraints on the fresh permutations are independent. Each successful path determines a collision. For fixed labels and priorities a scan has a unique first eligible record. Hence two distinct paths cannot be realized by the same seed.
\end{proof}

\begin{lemma}[A single transition]\label{lem:local}
Suppose $z$ strictly precedes $y$ and $y$ is at or before $a$ in both current orders. In each order $\rho$, assume
\[
  4|[y,a)_\rho|\le |[z,a)_\rho|.
\]
Then the probability of both scans ending this step at $a$ is at least $1/(2W_j(z,a))$.
\end{lemma}
\begin{proof}
The label $a$ has the highest priority on $U_j(z,a)$ with probability $1/W_j(z,a)$. Given this event the priorities within $U_j(z,a)\setminus\{a\}$ have uniform relative order. In each list the maximum of $[z,a)_\rho$ is uniform in that interval. An intervening record in $[y,a)_\rho$ would place that maximum in $[y,a)_\rho$. The probability of this event is at most $1/4$ per list. The union bound leaves conditional probability at least $1/2$. This argument allows $a=y$ and makes no independence assumption between the two lists.
\end{proof}

\subsection{A finite bound with explicit depth dependence}
Fix a common subsequence $c_0,\ldots,c_{k-1}$. The following bound is useful because its constants are uniform in the number of levels.

\begin{theorem}[Separated steps]\label{thm:mass}
Let $m,d,B$ be positive integers with $2m\le k$, $\log B\ge2$,
$B^{2d}\le m$ and $32nd\le Bm$. Then
\begin{equation}\label{eq:mass}
 n^2p_d\ \ge\ \frac m2 \left(\frac{m\log B}{32n}\right)^d .
\end{equation}
\end{theorem}
\begin{proof}
For level $j=1,\ldots,d$, choose a positive integer $t_j$ from the band
\[
  \mathcal B_j=[B^{2(d-j)}, B^{2(d-j)+1})\cap\mathbb Z.
\]
Adjacent steps satisfy $B t_{j+1}\le t_j$. For a start $0\le i<m$, put $i_0=i$ and $i_j=i_{j-1}+(-1)^{j-1}t_j$, and let $x_j=c_{i_j}$. All indices lie in $[i,i+t_1]$, which is contained in $[0,k-1]$. The successive intervals are nested along the common subsequence. In either order oriented for step $j$, $x_{j-1}$ strictly precedes $x_d$ and $x_d$ is at or before $x_j$. If $j<d$, then $x_{j+1}$ is at or before $x_d$ in this same orientation. The paths are distinct across the choices of $i$ and $t$ since the label sequence recovers every chain index.

Fix the vector $t$ and write $W_j(i)=W_j(x_{j-1},x_j)$. When $i$ increases by one, both chain indices of the $j$th interval increase by one. In each ranking any label belongs to at most $t_j+1$ such intervals. Indeed, if two starting indices differ by more than $t_j$, the corresponding intervals are disjoint. Double counting gives
\[
   \sum_{i=0}^{m-1} W_j(i)\le 2n(t_j+1)\le 4nt_j .
\]
Consequently at least $m/2$ starts satisfy
\begin{equation}\label{eq:stretch}
  \sum_{j=1}^d W_j(i)/t_j\le 8nd/m .
\end{equation}
This one condition is used twice. First, for any nonfinal step,
\[
 4W_{j+1}(i)\le (32nd/m)t_{j+1}\le Bt_{j+1}\le t_j .
\]
The suffix $[x_d,x_j)$ is contained in the next closed interval, read in reverse. Meanwhile $[x_{j-1},x_j)$ contains at least $t_j$ common labels. This proves the hypotheses of Lemma~\ref{lem:local}. At the final step the suffix is empty.

Second, apply the arithmetic--geometric mean inequality to the $d$ summands in~\eqref{eq:stretch}. It gives $\prod_j W_j(i)/t_j\le(8n/m)^d$. For each retained start, independence across levels therefore gives
\[
    \prod_{j=1}^d q_j(x)\ \ge\ \prod_{j=1}^d\frac1{2W_j(i)}
    \ \ge\ \left(\frac m{16n}\right)^d\prod_{j=1}^d\frac1{t_j}.
\]
The set of retained starts can vary with $t$. For each fixed $t$ there are still at least $m/2$ of them. Sum over all step vectors by Lemma~\ref{lem:sum}. Every band contributes a factor $\sum_{t\in\mathcal B_j}1/t\ge(\log B)/2$, for example by comparison with the integral of $1/x$. Multiplying the $d$ factors proves~\eqref{eq:mass}.
\end{proof}

\subsection{Choosing the depth}
\begin{proof}[Proof of the upper bound in Theorem~\ref{thm:main}]
Set $X=\log n$, $Y=\log X$, $d=\lceil Y\rceil$ and $B=\lfloor\exp(X/(4d))\rfloor$. For sufficiently large $n$,
\begin{equation}\label{eq:scales}
  d\le2Y,\qquad X\le4^d,\qquad
  \log B\ge X/(8d)\ge2,\qquad
  B\ge128dX,\qquad 8B^{2d}X\le n .
\end{equation}
Indeed, $X/(4d)$ grows faster than $\log(128dX)$, the floor costs at most a factor of two, and $B^{2d}\le\sqrt n$. The auxiliary parameter $B$ appears only in the analysis.

Take $k=\LCS(\pi,\sigma)$. If $kX\le8192nY$, then $p_d\ge1/n$ already gives $S/p_d\le8192\Rrate$. Otherwise $m=\lfloor k/2\rfloor\ge k/3$ and $mX\ge n$. Equations~\eqref{eq:scales} imply $B^{2d}\le m$ and $32nd\le Bm$. Moreover
\[
  \frac{m\log B}{32n}\ \ge\ \frac{kX}{768nd}\ >\ 4 .
\]
Theorem~\ref{thm:mass} gives $n^2p_d\ge m4^d/2\ge kX/6$. Thus $S/p_d\le 6n/X$ in this case. The upper constraint in~\eqref{eq:fit} follows from Lemma~\ref{lem:chain}. Since $\log\log n/\log n\to0$, this completes Theorem~\ref{thm:main}.
\end{proof}

For intuition, fix $d$ instead. With $B=\lfloor n^{1/(4d)}\rfloor$ and $k\ge n/(\log n)^{d/(d+1)}$, the size and separation hypotheses hold for sufficiently large $n$ depending on $d$. Equation~\eqref{eq:mass} gives $np_d\ge c_d(k/n)^{d+1}(\log n)^d$ for a constant $c_d>0$. Below that threshold use $np_d\ge1$. The resulting fixed-depth upper bound is $O_d(n/(\log n)^{d/(d+1)})$. The proof of Theorem~\ref{thm:main} uses the uniform finite inequality directly so it does not need to extrapolate a fixed-depth asymptotic.

\paragraph{Why the gain saturates.}
To see what limits the hash, put the multiples of $r$ in increasing order after a decreasing prefix of all other labels. The identity list and this list share at least $n/r$ ordered labels. To turn from one of these labels to another, a scan must often cross a long interval in at least one ranking. The probability of agreement at a specific turning point is then at most the reciprocal of the union size of the two intervals. Appendix~\ref{sec:lower} constructs weights under which these transition bounds contract in both directions. This gives a single hard pair for all scan depths. Appendix~\ref{sec:curve} varies the weights separately from the spacing $r$ to recover the precise dependence on $d$.

\section{What remains between the bounds}\label{sec:discussion}

How much does the optimal loss improve on the elementary bound $n$? Define the gain $G(n)=n/\opt$. Theorems~\ref{thm:main} and~\ref{thm:curve} imply
\[
 \frac{\log n}{8192\log\log n}\le G(n)
      \le \exp\!\big(180(\log n)^{2/3}\big).
\]
In particular $G(n)$ diverges, and $\log G(n)=o(\log n)$. Determining its order remains open. The numerical constants in~\eqref{eq:sandwich} are loose. The explicit lower bound first exceeds one when $\log n>180^3$, so the formula is intended as an asymptotic statement.

\clearpage
\subsection{A witness with a long common subsequence}
The finite proof gives more information about the pairs on which the constraints conflict. For the parameters of Theorem~\ref{thm:finite}, suppose a nonnegative unit-ball score satisfies only the upper constraint $P\le\Sim$ on pairs with $\LCS\le Ab^{2k}$. The estimate at the small masks and the transfer in Section~\ref{sec:transfer} still give
\[
 np([L])\le R,\qquad R=3^L(Ab^{2k}+n\eta)+n\eta .
\]
In the all-forward experiment, let $E$ be the event that the left words are distinct. We have $\Prb(E)\ge1/2$, and on $E$ the LCS is at least $n/A$. By nonnegativity,
$\E[P\mid E]\le 2R/n$. Thus some pair with $\LCS\ge n/A$ has score at most $2R/n$. On that pair the retained fraction $P/\Sim$ is at most $2AR/n$. In particular, with the parameters in Section~\ref{sec:transfer}, this is at most $1/\lowrate$. Suppressing spurious scores on pairs with short common subsequences forces a loss on a pair with a long one. For clarity, the loss here already follows from upper constraints on pairs with $\LCS\le \exp(23k^2)$, and is witnessed on a pair with $\LCS\ge n\exp(-15k^2)$. These ranges are disjoint for sufficiently large $n$. The cap in this argument is proportional to similarity, so it imposes more than a single far-pair threshold.

\subsection{Open questions}
\paragraph{Which part of the lower bound costs the most?}
The number of trees $t$ helps suppress high-order effects through $t^{-k}$, yet it also increases the number of colors in the LCS bound. Increasing $k$ recovers the lost mixing but makes the factor $b^{2k}$ larger. Even a sharper finite-difference coefficient would leave these two costs. It would be useful to find distributions that preserve a long subsequence without paying separately for the identity of each tree.

\paragraph{What could improve the construction?}
The pair in Appendix~\ref{sec:lower} works for every independent choice of the number of scans. In particular, indefinitely repeating the same rule cannot improve its asymptotic order. The proof uses independence of the priorities when conditioning on a turning point. Correlated choices across scans would require a different analysis, including a proof that colliding tests still form a common subsequence.

\paragraph{Which restrictions matter?}
Let $\Delta_{\rm vec}$ be the infimum of the losses allowed in Theorem~\ref{thm:factor}. We have $\lowrate\le\Delta_{\rm vec}\le\opt$. How large can $\opt/\Delta_{\rm vec}$ be? A growing ratio would quantify the extra cost of requiring a representation by random partitions. The optimal order of either quantity remains unknown. A separate question concerns schemes with small outputs or efficient evaluation. Our upper construction may return the entire input on failure. Our lower bound assumes neither an evaluation budget nor a bound on output length, and it does not imply a query-time lower bound for near-neighbor search.

\clearpage
\appendix
\section{One obstruction for all depths}\label{sec:lower}

A pointwise bound on the chance of taking the next step seems promising, but summing reciprocal lengths can cost a harmonic factor at each step. We instead fix the test label and weight the \emph{starting} labels. On the pair constructed below, the same weights work for both directions. This gives a geometric bound on the total mass over arbitrarily long paths.

\subsection{A pair with a sparse common subsequence}
Fix an integer $2\le r\le n$. Take $\pi$ to be the natural order. Let $C$ consist of all multiples of $r$ in $[n]$, including zero. In $\sigma$ place all labels outside $C$ first in decreasing order, then $C$ in increasing order. For example, for $n=12$ and $r=3$ we obtain
\[
 \sigma=(11,10,8,7,5,4,2,1,\ \underbrace{0,3,6,9}_{C}).
\]
We have $|C|=\lceil n/r\rceil$ and $S\ge 1/r$. Write $b\ch a$ if $b$ strictly precedes $a$ in both forward orders. In that case $a\in C$. Put $W(b,a)=|[b,a]_\pi\cup[b,a]_\sigma|$. For such pairs,
\begin{equation}\label{eq:sparse}
 W(b,a)\ge a-b+1,\qquad
 W(b,a)=a+1\quad\text{if } b\notin C .
\end{equation}
The first interval gives the inequality. For the equality, the second interval also includes every nonmultiple below $b$ and every multiple up to $a$, and neither interval includes a label larger than $a$. Reversing both orders and exchanging the endpoints preserves the union.

Fix $y$. Let $F_t^\varepsilon(z)$ be the probability that two scans from $z$ starting in direction $\varepsilon$ agree at every step and finish at $y$ after $t$ levels. We suppress $y$ in $F$. We have $F_0^\varepsilon(z)=\ind_{\{z=y\}}$ and $F_t^\varepsilon(y)=1$. For $z\ne y$,
\begin{equation}\label{eq:dominate}
 F_{t+1}^\varepsilon(z)\le\sum_a K_y^\varepsilon(z,a)F_t^{-\varepsilon}(a).
\end{equation}
Here $K_y^\varepsilon(z,a)$ is zero unless $z<y\le a$ in both orders read in direction $\varepsilon$. On that support it is the reciprocal of the size of the union of the two closed intervals between $z$ and $a$. Indeed, $a$ must be the highest-priority label in the union. Dropping the other conditions on the first step gives~\eqref{eq:dominate}, by independence of the remaining priorities. In particular the kernel has a zero row at $z=y$. As the two inputs are distinct,
\begin{equation}\label{eq:avg}
   n^2p_d=\sum_y\sum_z F_d^+(z).
\end{equation}
If $y\notin C$, only $z=y$ can contribute to the inner sum, which is then one.

\subsection{Contracting both directions}
Assume $64\le r\le n$ from now on. Set $\alpha=32/r$ and $E=\exp(64(1+\log n)/r)$.
\begin{lemma}[Reciprocal sum]\label{lem:weight}
There are positive weights $w_0,\ldots,w_n$ in $[1/E,1]$ with $w_0=1$ such that for $0\le u,h\le n$,
\begin{equation}\label{eq:hilbert}
 u w_u\le (u+h)w_h,\qquad
 \sum_{g=1}^n \frac{w_g}{r(g+h)}\le \frac{w_h}{8}.
\end{equation}
\end{lemma}
\begin{proof}
Set $w_0=w_1=1$ and $w_{g+1}=(1-\alpha/g)w_g$ for $1\le g\le n$, defining one extra weight. These weights decrease weakly, and $gw_g$ increases weakly since $1-\alpha(g+1)/g\ge0$. Considering $u\le h$ and $u>h$ proves the first inequality. The estimate $\log(1-x)\ge-2x$ on $[0,1/2]$ gives $\log w_g\ge-2\alpha(1+\log n)$.

Two telescoping identities give
\[
  \sum_{g=1}^h w_g=\frac{h w_{h+1}}{1-\alpha},
  \qquad
  \sum_{g=h+1}^n \frac{w_g}{g}
        =\frac{w_{h+1}-w_{n+1}}{\alpha}.
\]
For the first, subtract $(g-1)w_g$ from $gw_{g+1}$. For the second, subtract $w_{g+1}$ from $w_g$. In the reciprocal sum, use $g+h\ge h$ on the first range when it is nonempty, and $g+h\ge g$ on the second. The resulting coefficient on $w_h$ is at most $(1/(1-\alpha)+1/\alpha)/r\le 1/8$.
\end{proof}

\begin{lemma}[A common weight for the two scans]\label{lem:column}
For each test $y=rv\in C$, define
\[
  \lambda(z)=
   \begin{cases} w_{|u-v|} & z=ru\in C,\\
                  w_v/4 & z\notin C .
   \end{cases}
\]
For every endpoint $a$ and either direction,
$\sum_z\lambda(z)K_y^\varepsilon(z,a)\le\lambda(a)/2$.
\end{lemma}
\begin{proof}
In a forward scan, every nonzero column has $a=r(v+h)$ with $h\ge0$. The starts in $C$ have the form $z=r(v-g)$ with $g\ge1$. By~\eqref{eq:sparse} their total contribution is at most $\sum_{g=1}^n w_g/(r(g+h))\le w_h/8$. There are at most $rv$ starts outside $C$ and their total contribution is at most
\[
   \frac{rv\,w_v}{4(r(v+h)+1)}\le \frac{w_h}{4}
\]
by the first inequality of~\eqref{eq:hilbert}. The sum is at most $\lambda(a)/2$.

In a backward scan all contributing starts satisfy $y\ch z$, so $z=r(v+g)$ with $g\ge1$. When $a=r(v-h)$ is in $C$, their total is again at most $w_h/8$. When $a\notin C$, the interval size is $W(a,z)=r(v+g)+1$ by~\eqref{eq:sparse}. Thus the total in this case is at most $\sum_{g=1}^n w_g/(r(g+v))\le w_v/8=\lambda(a)/2$.
\end{proof}

\begin{proof}[Proof of the simultaneous obstruction in Theorem~\ref{thm:curve}]
For $y\in C$ let $M_t^\varepsilon=\sum_z\lambda(z)F_t^\varepsilon(z)$. Since $\lambda(y)=1$, equation~\eqref{eq:dominate} and Lemma~\ref{lem:column} yield
\[
    M_0^\varepsilon=1,\qquad
    M_{t+1}^\varepsilon\le 1+\tfrac12 M_t^{-\varepsilon}.
\]
Thus $M_t^\varepsilon\le2$ at every depth. Each $\lambda(z)\ge1/(4E)$, so $\sum_z F_t^\varepsilon(z)\le8E$. Using the exact contribution of the remaining tests in~\eqref{eq:avg} gives
\begin{equation}\label{eq:obstruction}
   n^2p_d\le n+8\lceil n/r\rceil E\qquad\text{for every }d .
\end{equation}

With $X=\log n$, $Y=\log X$, choose $r=\lceil256X/Y\rceil$. Eventually $64\le r\le n$, $rY\le257X$, and $E\le\exp(Y/2)=\sqrt X\le r$. Hence $n^2p_d\le17n$. The common subsequence gives
\[
   \frac{S}{p_d}\ge\frac{n}{17r}\ge\frac{\Rrate}{4369}.
\]
The pair was chosen before $d$. The same inequality holds after averaging collision probabilities over any independent choice of depth. Even a countable mixture can use a finite alphabet by naming each hash class by its least member in a fixed order of the finite input space.
\end{proof}

\section{The tradeoff at every depth}\label{sec:curve}
\begin{proof}[Proof of Theorem~\ref{thm:curve}]
For $d\ge d_*$ the claim follows from persistence and the simultaneous obstruction. Throughout the rest of the proof let $1\le d\le d_*$. Write
\[
  X=\log n,\qquad Y=\log X,\qquad T=(X/d)^{1/(d+1)},\qquad R=T^d .
\]
Then $dRT=X$, $T\ge1$, and our target is $\Theta(n/R)$, uniformly in $d$.

\paragraph{Upper bound.}
Let $B_0$ be the base in~\eqref{eq:scales} for $d_*$. Set $B=B_0^{\lfloor d_*/d\rfloor}$. As $d_*/2\le d\lfloor d_*/d\rfloor\le d_*$, we have
\[
  \log B\ge X/(16d)=RT/16,\quad
  B\ge128dX,\quad 8B^{2d}X\le n .
\]
When $kR\le8192n$, the bound $p_d\ge1/n$ suffices. Otherwise $m=\lfloor k/2\rfloor\ge k/3$ and $mX\ge mR\ge n$. This ensures the hypotheses of Theorem~\ref{thm:mass}. Moreover $m\log B/(32n)\ge mRT/(512n)>T$, so $n^2p_d\ge mR/2\ge kR/6$. Together these cases give $\Delta_d(n)\le8192n/R$.

\paragraph{Lower bound.}
For $T\le1024$ we have $n/R=ndT/X\le2048\Rrate$. The same pair as in Appendix~\ref{sec:lower} suffices. For larger $T$ the worst pair may depend on $d$. Choose
\[
   r=\lceil1024 R\rceil,\qquad s=\lceil128 RT\rceil .
\]
These integers satisfy $64\le r\le n$ and $r\le s$. Construct the rankings with stride $r$ as in Section~\ref{sec:lower}, but define the weights from Lemma~\ref{lem:weight} with parameter $s$. This separates the spacing of the common subsequence from the rate at which its weights decay.

To see the effect, write $c=s/r\ge1$ and $E_s=\exp(64(1+X)/s)$. The reciprocal sum in~\eqref{eq:hilbert} with denominator $r(g+h)$ is now at most $c w_h/8$. The forward contribution from starts outside $C$ still costs at most $w_h/4$. Thus the proof of Lemma~\ref{lem:column} gives a bound of $c\lambda(a)$ on either weighted column. The resulting recurrence $M_{t+1}^\varepsilon\le1+cM_t^{-\varepsilon}$ implies $M_d^\varepsilon\le(2c)^d$. For $y\in C$ it follows that
\[
  \sum_z F_d^+(z)\le 4 E_s (2c)^d.
\]
Since $s\ge128X/d$, we have $E_s\le e^d\le3^d$. Since $s\le129RT$ and $r\ge1024R$, we also have $6c\le T$. Consequently the last display is at most $4T^d=4R$. Summing over all $y$ gives $n^2p_d\le17n$, using $R\le r$ and $\lceil n/r\rceil\le2n/r$. Hence $\Delta_d(n)\ge n/(17r)\ge n/(17\cdot1025R)$.

A single lower constant $1/9{,}000{,}000$ covers both regimes of $T$. The estimates hold with a common cutoff in $n$.
\end{proof}

\begin{corollary}[Depth needed to reach the optimal order in this family]\label{cor:depth}
For a positive integer sequence $d=d(n)$, the bound $\Delta_d(n)=O(\Rrate)$ holds if and only if $d=\Omega(\log\log n)$.
\end{corollary}
\begin{proof}
For $d\le d_*$ the ratio of the two rates is $(d/Y)\exp((Y-\log d)/(d+1))$. If $d\ge cY$ for a constant $c>0$, this is bounded, and larger depths are covered by saturation. If $d/Y$ tends to zero on a subsequence, the ratio is at least $\exp(Y/(4d))/(Y/d)$ there for large $n$, which diverges.
\end{proof}

\section{Why changing the sampling law of one scan is insufficient}\label{sec:single}

For one scan we can remove the independence and uniformity assumptions entirely. The obstruction has two parts. A short common subsequence puts a separate cap on each interval weight. A long sparse subsequence then suffers from all these caps at once.

\begin{theorem}[One scan with arbitrary seed law]\label{thm:small}
Allow any input-independent joint law of the start, test and priority permutation in a single forward scan. Keep the success and failure rules of Algorithm~\ref{alg:alt}. Among feasible schemes of this form, the minimum distortion is $\Theta(n/\sqrt{\log n})$.
\end{theorem}
\begin{proof}
The uniform upper bound follows from Theorem~\ref{thm:curve} with $d=1$. For the lower bound take any feasible joint distribution of the seed $(z,y,\tau)$, with distortion $\Delta$. Relabel both orders by the same independent uniform bijection before applying the hash. Since $S$ is invariant under relabeling, both inequalities in~\eqref{eq:fit} hold for the averaged collision probability $\bar p$ with the same $\Delta$.

For distinct inputs, collisions require both tests to succeed. The choice $z=y$ contributes a constant $b$. For $z\ne y$ we need $z\ch y$ and the priority at $y$ to be highest on the union of the two intervals. Any two triples consisting of the two marked endpoints and their union of the same size are related by a relabeling. Thus for some nonnegative function $g$ we have
\[
     \bar p=b+\sum_{z\ch a} g(W(z,a)).
\]
The contribution $g$ includes the probability of selecting the two endpoints. This representation allows arbitrary dependence between the priorities and the endpoints.

The pair of opposite orders has no common strict pair, so $b\le1/n$. For each $2\le w\le n$, divide the identity list into full blocks of $w$ consecutive labels and a possible remainder. Reverse the order of the blocks. Inside each full block, keep two successive halves of sizes $\lfloor w/2\rfloor$ and $\lceil w/2\rceil$ in that order and reverse each half internally. Reverse the remainder internally. For $n\ge4$ the orders are distinct and the longest common subsequence has length two. Every pair going from the first half to the second in a full block has interval union equal to that block. Nonnegativity therefore gives
\[
 \lfloor n/w\rfloor\lfloor w/2\rfloor\lceil w/2\rceil g(w)\le 2/n,
 \qquad
 g(w)\le 18/(n^2w).
\]
Indeed, the number of blocks is at least $n/(2w)$ and the product of the two half sizes is at least $2w^2/9$.

Return to the sparse pair of Section~\ref{sec:lower}, now with $r=\lceil\sqrt{1+\log n}\rceil$. Only $a\in C$ contribute. For each such $a$,
\[
  \sum_{z\ch a}\frac1{W(z,a)}
    \le 1+\frac{1+\log n}{r}.
\]
Starts outside $C$ contribute at most one by~\eqref{eq:sparse}, and the others contribute a harmonic sum divided by $r$. Hence $\bar p\le 1/n+(18/n^2)\lceil n/r\rceil(1+(1+\log n)/r)=O(1/n)$. Since $S\ge1/r$, the averaged lower constraint forces $\Delta=\Omega(n/\sqrt{\log n})$.
\end{proof}

This argument applies also to any feasible nonnegative additive formula of the displayed form. An alternating scan can give different chances of recovering a test label for pairs having the same outer interval size. The order of the labels inside the interval affects the next scan.

\clearpage
\section{Formal statements and proof checks}\label{sec:formal}

In Lean~4.19.0 with a pinned Mathlib revision, \code{Power.sandwich} states that for all sufficiently large $n$ there is a least feasible real $D$ in the list formulation and $\lowrate\le D\le8192\Rrate$.

\paragraph{Input representation.}
The external definition takes a permutation from positions to labels. For the two lists, the formal LCS is the maximum length in the intersection of their sets of subsequences. The proof works internally with the inverse permutations $p,q$ from labels to positions. A common subsequence gives a set $A$ such that $p(i)<p(j)$ implies $q(i)<q(j)$ for $i,j\in A$. Conversely, filtering the first list to such a set gives a sublist of the second because the induced strict orders coincide and all labels are distinct. The two maxima agree. The record development uses natural-valued positions, and forgetting the bound on positions preserves this same predicate.

\paragraph{Probability and quantifiers.}
For every finite output type, the external definition permits any nonnegative real masses on all function tables with sum one. It sums the masses of exactly the tables agreeing on the input pair. The partition proof combines the masses of repeated tables, and the construction proof rewrites the count of successful seeds as the collision probability of a uniform mixture. The finite quantitative lower bound and the alternate exponent argument share the order and operator lemmas. The alternate argument uses a weaker branching estimate and a separate parameter choice.

\begin{center}
\small
\setlength{\tabcolsep}{4pt}
\begin{tabular}{@{}ll@{}}
\toprule
Mathematical statement & Selected declarations\\
\midrule
Lists, table laws and attainment & \code{original\_lcs}, \code{original\_iff}, \code{original\_minimum}\\
Order separation & \code{short\_lcs}, \code{long\_lcs}, \code{prob\_inj}\\
Moment and local approximation & \code{moment}, \code{Anova.scalar}, \code{Factor.truncate}\\
Mask transfer & \code{tree\_flip}, \code{branch\_linear}, \code{extrapolate\_three}\\
Theorem~\ref{thm:factor} & \code{Factor.finite\_general}, \code{factor\_bound}\\
Corollaries~\ref{cor:cross} and~\ref{cor:gamma} & \code{asymmetric\_bound}, \code{gammaTwo\_bound}\\
Record construction & \code{Ulam.multi\_mass}, \code{Ulam.recursive\_upper}\\
Theorem~\ref{thm:curve} & \code{Ulam.depth\_tight}, \code{Ulam.depth\_saturation}\\
Appendices~\ref{sec:lower} and~\ref{sec:single} & \code{Ulam.hard\_pair}, \code{Ulam.record\_tight}\\
Theorem~\ref{thm:main} & \code{records\_kernel}, \code{sandwich}, \code{exponent}\\
\bottomrule
\end{tabular}
\end{center}
Names use the \code{Power} namespace unless explicitly prefixed by \code{Ulam}. The machine-checked version of Theorem~\ref{thm:factor} uses finitely many real coordinates. The span reduction, the Gram-matrix observation, arbitrary seed spaces and the discussion in Section~\ref{sec:discussion} are handled in the text.

\paragraph{Reproduction and scope.}
The source and proof scripts are available at \url{https://github.com/PUITAR/ulam-lsh-distortion}. Run \code{./review.sh} in the \code{lean} directory to build the development, display the statement and axiom checks, and replay the project declarations in a fresh Lean kernel environment with the same upstream dependencies. The axiom scan finds only propositional extensionality, classical choice and quotient soundness. This check uses Lean's own kernel. It does not independently validate the translation from the written mathematics or claims about prior literature. The construction, proofs, code and exposition were developed with AI assistance.

\clearpage
\phantomsection


\addcontentsline{toc}{section}{References}
\begin{thebibliography}{BCFM00}
\small
\setlength{\itemsep}{5pt plus 1pt}
\setlength{\parskip}{0pt}

\bibitem[ACPS18]{acps}
Martin Aum{\"u}ller, Tobias Christiani, Rasmus Pagh, and Francesco Silvestri.
\href{https://doi.org/10.1145/3196959.3196976}{Distance-sensitive hashing}.
In \emph{PODS}, pp.~89--104, 2018.

\bibitem[AIK09]{aik}
Alexandr Andoni, Piotr Indyk, and Robert Krauthgamer.
\href{https://doi.org/10.1137/1.9781611973068.94}{Overcoming the $\ell_1$ non-embeddability barrier: algorithms for product metrics}.
In \emph{SODA}, pp.~865--874, 2009.

\bibitem[AK10]{ak}
Alexandr Andoni and Robert Krauthgamer.
\href{https://doi.org/10.1137/080716530}{The computational hardness of estimating edit distance}.
\emph{SIAM Journal on Computing}, 39(6):2398--2429, 2010.

\bibitem[AR94]{ar}
Noga Alon and Yuval Roichman.
\href{https://doi.org/10.1002/rsa.3240050203}{Random Cayley graphs and expanders}.
\emph{Random Structures \& Algorithms}, 5(2):271--284, 1994.

\bibitem[BCFM00]{bcfm}
Andrei Z. Broder, Moses Charikar, Alan M. Frieze, and Michael Mitzenmacher.
\href{https://doi.org/10.1006/jcss.1999.1690}{Min-wise independent permutations}.
\emph{Journal of Computer and System Sciences}, 60(3):630--659, 2000.

\bibitem[Bro97]{broder}
Andrei Z. Broder.
\href{https://doi.org/10.1109/SEQUEN.1997.666900}{On the resemblance and containment of documents}.
In \emph{Compression and Complexity of Sequences}, pp.~21--29, 1997.

\bibitem[CGKK18]{cgkk}
Moses Charikar, Ofir Geri, Michael P. Kim, and William Kuszmaul.
\href{https://doi.org/10.4230/LIPIcs.ICALP.2018.34}{On estimating edit distance: alignment, dimension reduction, and embeddings}.
In \emph{ICALP}, LIPIcs 107, pp.~34:1--34:14, 2018.

\bibitem[CGKT26]{cgkt}
Flavio Chierichetti, Mirko Giacchini, Ravi Kumar, and Erasmo Tani.
\href{https://doi.org/10.4230/LIPIcs.APPROX/RANDOM.2026.59}{On the LSH distortion of Ulam and Cayley similarities}.
In \emph{APPROX/RANDOM}, LIPIcs 392, pp.~59:1--59:21, 2026.
\href{https://arxiv.org/abs/2605.11921}{Full version, arXiv:2605.11921}.

\bibitem[Cha02]{charikar}
Moses S. Charikar.
\href{https://doi.org/10.1145/509907.509965}{Similarity estimation techniques from rounding algorithms}.
In \emph{STOC}, pp.~380--388, 2002.

\bibitem[CK06]{ck}
Moses Charikar and Robert Krauthgamer.
\href{https://doi.org/10.4086/toc.2006.v002a011}{Embedding the Ulam metric into $\ell_1$}.
\emph{Theory of Computing}, 2(11):207--224, 2006.

\bibitem[CK15]{ckfun}
Flavio Chierichetti and Ravi Kumar.
\href{https://doi.org/10.1145/2816813}{LSH-preserving functions and their applications}.
\emph{Journal of the ACM}, 62(5), article~33, 2015.

\bibitem[CKPT19]{ckpt}
Flavio Chierichetti, Ravi Kumar, Alessandro Panconesi, and Erisa Terolli.
\href{https://doi.org/10.1137/17M1127752}{On the distortion of locality sensitive hashing}.
\emph{SIAM Journal on Computing}, 48(2):350--372, 2019.

\bibitem[IM98]{im}
Piotr Indyk and Rajeev Motwani.
\href{https://doi.org/10.1145/276698.276876}{Approximate nearest neighbors: towards removing the curse of dimensionality}.
In \emph{STOC}, pp.~604--613, 1998.

\bibitem[MNT20]{mnt}
Ji\v{r}\'{i} Matou\v{s}ek, Aleksandar Nikolov, and Kunal Talwar.
\href{https://doi.org/10.1093/imrn/rny033}{Factorization norms and hereditary discrepancy}.
\emph{International Mathematics Research Notices}, 2020(3):751--780, 2020.

\bibitem[NMS14]{nms}
Behnam Neyshabur, Yury Makarychev, and Nathan Srebro.
\href{https://doi.org/10.1007/978-3-319-11662-4_22}{Clustering, Hamming embedding, generalized LSH and the max norm}.
In \emph{ALT}, LNCS 8776, pp.~306--320, 2014.

\bibitem[NS15]{ns}
Behnam Neyshabur and Nathan Srebro.
\href{https://proceedings.mlr.press/v37/neyshabur15.html}{On symmetric and asymmetric LSHs for inner product search}.
In \emph{ICML}, PMLR 37, pp.~1926--1934, 2015.

\bibitem[O'D14]{odonnell}
Ryan O'Donnell.
\href{https://doi.org/10.1017/CBO9781139814782}{\emph{Analysis of Boolean Functions}}.
Cambridge University Press, 2014.

\bibitem[OWZ14]{owz}
Ryan O'Donnell, Yi Wu, and Yuan Zhou.
\href{https://doi.org/10.1145/2578221}{Optimal lower bounds for locality-sensitive hashing (except when $q$ is tiny)}.
\emph{ACM Transactions on Computation Theory}, 6(1), article~5, 2014.
\end{thebibliography}
\end{document}